\documentclass[11pt,a4paper]{article}
\usepackage[margin=25mm]{geometry}
\usepackage[T1]{fontenc}
\usepackage{newtxtext,newtxmath}
\usepackage{amsmath,booktabs,graphicx,xcolor,microtype}
\usepackage{placeins}
\usepackage[numbers,sort&compress]{natbib}
\usepackage[hidelinks,pdfencoding=auto]{hyperref}
\usepackage[font=small,labelfont=bf,skip=6pt]{caption}
\graphicspath{{figs/}}
\definecolor{acc}{HTML}{A51E37}
\newcommand{\loss}{\mathcal{L}}

\newcommand{\CommonCases}{c3--c10}

\newcommand{\BrSmallSe}{0.096}
\newcommand{\BrSmallN}{8}

\newcommand{\BrSmallAbs}{0.077}

\newcommand{\BrSmallDeeper}{4}

\newcommand{\LibRandomMean}{$-$0.169}
\newcommand{\LibRandomSe}{0.030}

\newcommand{\LibRandomAbs}{0.169}

\newcommand{\LibAllocMean}{$-$0.016}
\newcommand{\LibAllocSe}{0.013}
\newcommand{\LibAllocN}{8}

\newcommand{\LibAllocDeeper}{5}
\newcommand{\LibAllocA}{$-$0.972}

\newcommand{\LibAllN}{10}

\newcommand{\LibAllDeeper}{7}
\newcommand{\LibAllA}{$-$0.978}
\newcommand{\LibAllB}{$-$0.957}
\newcommand{\BrTrMean}{$-$0.103}
\newcommand{\BrTrSe}{0.050}
\newcommand{\BrTrN}{8}

\newcommand{\BrTrDeeper}{6}

\newcommand{\BrBigMean}{$+$0.021}
\newcommand{\BrBigSe}{0.025}

\newcommand{\DonRepMean}{$+$0.005}
\newcommand{\DonRepSe}{0.011}

\newcommand{\HSevenMean}{$-$0.435}
\newcommand{\HSevenSe}{0.038}
\newcommand{\HSevenN}{48}

\newcommand{\HSevenDeeper}{47}

\newcommand{\BrTrRepMean}{$-$0.107}
\newcommand{\BrTrRepSe}{0.050}

\newcommand{\TrHalvSe}{0.112}

\newcommand{\TrHalvAbs}{0.139}

\newcommand{\DonUniMean}{$-$0.394}
\newcommand{\DonUniSe}{0.112}

\newcommand{\DonUniAbs}{0.394}

\newcommand{\DonUniA}{$-$0.957}
\newcommand{\DonUniB}{$-$0.562}
\newcommand{\BrTrNoTenMean}{$-$0.062}
\newcommand{\BrTrNoTenSe}{0.034}

\newcommand{\DonUniRefMean}{$-$0.380}
\newcommand{\DonUniRefSe}{0.128}

\newcommand{\DonUniRefAbs}{0.380}

\newcommand{\BrTrRepNoTenMean}{$-$0.072}
\newcommand{\BrTrRepNoTenSe}{0.041}

\newcommand{\DonUniNWord}{eight}

\newcommand{\DonUniRefNWord}{six}

\newcommand{\CkBrSOne}{$-$0.40}

\newcommand{\CkTrSOne}{$-$0.43}

\newcommand{\RoundsBigLo}{5}
\newcommand{\RoundsBigHi}{15}

\newcommand{\CopySmallRounds}{389}
\newcommand{\CopySmallZero}{205}

\newcommand{\RoundsSmallLo}{19}
\newcommand{\RoundsSmallHi}{33}

\newcommand{\TabN}{88}
\newcommand{\TabFeas}{79}
\newcommand{\TabMaxDiff}{$2.2\times10^{-4}$}
\newcommand{\QLib}{2.5}
\newcommand{\QFirst}{136{,}524}
\newcommand{\QRatio}{18}
\newcommand{\BrTrTLo}{$-$0.221}
\newcommand{\BrTrTHi}{$+$0.016}
\newcommand{\LibAllocTLo}{$-$0.047}
\newcommand{\LibAllocTHi}{$+$0.016}

\newcommand{\HeavyLo}{2.0}
\newcommand{\HeavyHi}{3.3}
\newcommand{\NoSqMax}{0.013}

\newcommand{\ShowLoss}{$-$0.956}
\newcommand{\ShowCase}{c3}

\newcommand{\LibPct}{78}
\newcommand{\LibTunings}{18{,}569}
\newcommand{\LibDesigns}{577}
\newcommand{\ScanMw}{3.5}
\newcommand{\TeamsAbove}{29}

\newcommand{\LadSolver}{$-$0.572}

\newcommand{\LadLib}{$-$0.957}
\newcommand{\LadLibBranch}{$-$0.972}

\hypersetup{pdftitle={Reusing optimised designs across gravitational-wave interferometer topologies},
  pdfauthor={Sebastian B\"ohler}}
\begin{document}
\begin{center}
{\Large\bfseries Reusing optimised designs across\\[2pt] gravitational-wave interferometer topologies\par}
\vspace{12pt}
{\large Sebastian B\"ohler\par}
\vspace{4pt}
University of T\"ubingen\par
\vspace{1pt}
{\small\href{mailto:s.boehler@student.uni-tuebingen.de}{\texttt{s.boehler@student.uni-tuebingen.de}}\par}
\vspace{6pt}
{\small December 2026\par}
\end{center}
\vspace{2pt}

\begin{abstract}
\noindent How much of an interferometer design can we reuse when the optical layout changes?
Our Learn2Design 2026 entry copied settings from previously optimised detectors and refined them with Adam.
It placed 13th of 110 teams with a mean feasible loss of $-0.418$ over ten unseen topologies.
After the competition we tested a quasi-Newton search inspired by VALLEY on the released topologies.
Our lowest four-hour mean loss came from branching, which copies successful designs during the run.
With 192 library starts, it averaged \LibAllocA\ on the eight evaluation topologies and
\LibAllA\ across all ten, including the two development topologies.
Its advantage over successive halving was uncertain. Under both rules, library starts beat random
starts on all eight evaluation topologies. The mean advantage was \LibRandomAbs{} $\pm$ \LibRandomSe\
(one standard error) with branching and \DonUniAbs{} $\pm$ \DonUniSe\ with halving.
All eight branching pairs passed an independent feasibility check. Six halving pairs passed,
with a mean advantage of \DonUniRefAbs{} $\pm$ \DonUniRefSe.
With 48 library starts, our faster solver reached a mean loss of $-0.887$ in 20 minutes.
The reference solver reached $-0.883$ in four hours.
\end{abstract}

\section{Introduction}
Two interferometers can share the same grid of mirrors and optical paths yet route light quite differently.
Replacing a beamsplitter can change which cavities build up power and which signals reach the detector.
A design copied from one grid to another can therefore violate a power limit before the first optimisation step.
Why start there at all?

In one design, changing a single mirror's tuning by a few millionths of a degree increased
noise by a third. A library preserves combinations of such precisely tuned settings.
We ask how much that information helps on a
different topology, and how much of the benefit we can recover by copying designs found during the run itself.

Learn2Design 2026 \citep{learn2design2026challenge} gave each team four hours per topology on one H100 GPU.
We first describe the physics behind our choice of starting points and the Adam search we submitted.
We then use the released topologies to compare starting points, search strategies and simulation speed.
Only the submitted search received an official score.

\section{The design problem}\label{sec:task}
\begin{figure}[t]
\centering
\includegraphics[width=\linewidth]{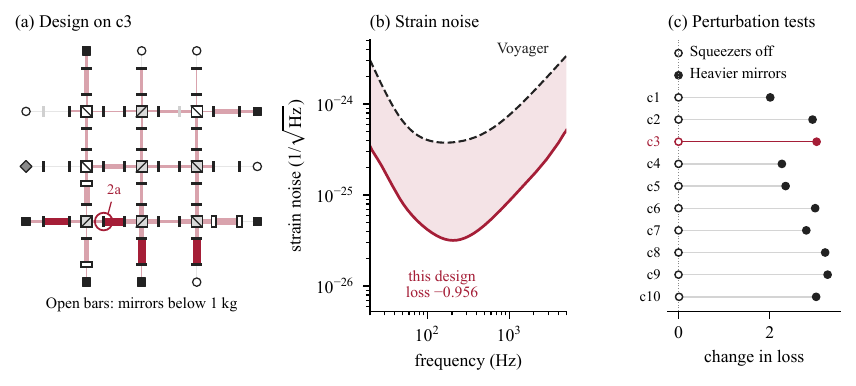}
\caption{\textbf{Where the power flows and which settings matter.}
(a) The original 192-start library run on topology \ShowCase\ (Sec.~\ref{sec:qn}).
Line width increases with log carrier power at the connecting ports. Red paths carry over 1\,MW.
Bars denote mirrors and diagonally divided squares denote beamsplitters. At the edges, squares,
circles and diamonds denote lasers, squeezers and detectors. The ring marks the mirror in Fig.~\ref{fig:transfer}.
(b) Strain noise sampled at 200 frequencies for display. The 50-frequency loss is \ShowLoss.
(c) Each row shows two separate changes to one endpoint, with all other settings fixed.
We turned off all squeezers or set every mirror lighter than 1\,kg to 200\,kg. Red marks \ShowCase.}
\label{fig:design}
\end{figure}

The benchmark fixes a $3{\times}3$ grid of optical cells and the components at its edges
(Fig.~\ref{fig:design}a). We choose about two hundred continuous settings, including reflectivities,
mirror masses, path lengths, laser powers and squeezing. A mirror's \emph{tuning} sets its microscopic
displacement in units of optical phase. The simulator treats this separately from the macroscopic path length.

The reference simulator, Differometor through dfbench \citep{differometor2025,dfbench2025}, computes
the strain amplitude spectral density $S(f)$. The loss compares it with the proposed Voyager detector
\citep{adhikari2020cryogenic} at 50 logarithmically spaced frequencies from 20\,Hz to 5\,kHz,
\[
  \loss=\frac{1}{50}\sum_{i=1}^{50}\log_{10}\frac{S(f_i)}{S_\mathrm{Voyager}(f_i)}.
\]
Lower is better. A reduction of 0.1 corresponds to about 21\,\% less noise in the geometric mean.
Power limits are 3.5\,MW on coated optics, 2\,kW on uncoated optics and 10\,mW at the detector.
The score averages the lowest feasible loss logged on each topology. The four-hour clock starts
when logging begins, within a total runtime limit of four hours and thirty minutes.

We developed our entry on the ten public Round-3 topologies. The ten Round-4 topologies (c1--c10)
were hidden until after the final evaluation. We used c1 and c2 to develop the later random-start methods
and report their comparisons on c3--c10. An earlier choice of when to replace a stalled search drew on
replays of all ten. The eight evaluation topologies therefore give a retrospective comparison.

We pair runs by topology. Unless stated otherwise, $\pm$ denotes one standard error across topologies,
the sample standard deviation of the paired differences divided by $\sqrt{n}$. This measures variation
across the cases we ran. It does not isolate variability between repeats. We give paired bootstrap
95\,\% confidence intervals (CIs) for the earlier experiments.

\section{What transfers between topologies?}\label{sec:why}
For a simple 4\,km cavity operating at 3.5\,MW, the 2\,kW limit on the input side implies a
half-width of about 7\,Hz under the single-cavity approximation. The corresponding resonance spans
less than $0.1^\circ$ in mirror tuning. The carrier phase at a mirror repeats every $180^\circ$.
Coupling several cavities changes the operating point, so copying the tuning preserves a useful
phase setting without guaranteeing that the new design is resonant or feasible.

\begin{figure}[t]
\centering
\includegraphics[width=\linewidth]{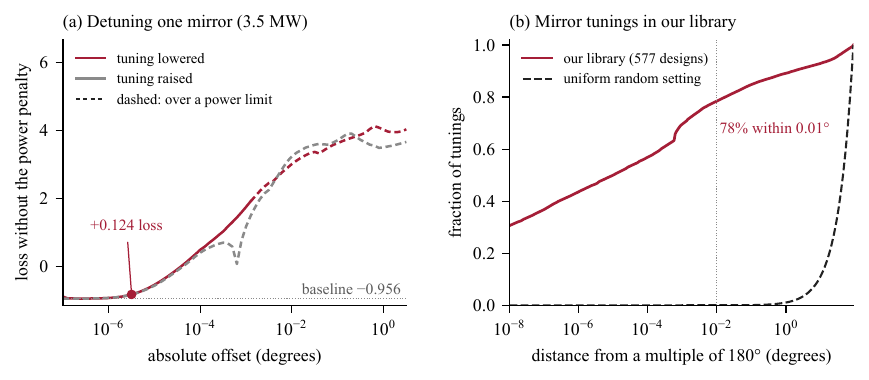}
\caption{\textbf{One mirror's sensitivity and the distribution of library settings.}
(a) The reference simulator reports noise loss separately from power violations. Dashed segments
touch an infeasible sample. The dot marks a feasible decrease of $3.16\times10^{-6}$ degrees.
(b) Cumulative fraction of mirror tunings within the stated distance of a multiple of $180^\circ$.
The step near $0.0006^\circ$ includes settings concentrated just inside the $\pm360^\circ$ bounds.
The dashed curve gives the probability for a uniform draw.}
\label{fig:transfer}
\end{figure}

The full design can be much more sensitive. We varied only the circled mirror in Fig.~\ref{fig:design},
which carries \ScanMw\,MW. Lowering its tuning by $3.16\times10^{-6}$ degrees raised the loss by 0.124.
Every increase we tested, starting at $10^{-7}$ degrees, exceeded a power limit
(Fig.~\ref{fig:transfer}a). This scan measures the response of the entire detector near a constraint.

In our expanded library, \LibPct\,\% of \LibTunings\ mirror tunings lay within $0.01^\circ$ of a multiple
of $180^\circ$, compared with about 0.01\,\% for a uniform draw (Fig.~\ref{fig:transfer}b).
We counted each of the \LibDesigns\ designs once, excluded mirrors below 1\,\% reflectivity
and omitted beamsplitters because their phase convention depends on incidence angle.
The distance measures how settings cluster. It cannot establish resonance in a coupled system.

Could we dispense with the library by initialising tunings at resonant bounds?
On 20 topologies this closed 68\,\% (95\,\% CI 60 to 76\,\%) of the gap between random and copied starts
in the best search merit after 1,500 Adam steps. Merit includes a penalty for power violations.
The sigmoid mapping also suppressed subsequent changes near the bounds, so this test combined two effects.
In a separate four-hour comparison on the ten Round-4 topologies, the bound initialisation produced
a mean feasible loss 0.41 higher than copying designs (95\,\% CI 0.25 to 0.56).

\section{An Adam search with library starts}\label{sec:entry}
We submitted a multi-start Adam search \citep{kingma2015adam} as Codabench entry 629.
Our library contained 278 optimised designs, or 800 entries including rotations.
A start copied each setting by grid position and property from a different topology.
For a missing match we used the source design's median for that property, or the midpoint of the
allowed range if the property was absent. We had used the parallel Adam search of
\citet{imbernoulli2026parallel} as an early baseline.

Up to 203 library starts and 16 random starts ran for 20, 30 and 40 Adam steps in successive rounds.
We kept 96 and then 32 candidates, protecting the 16 random starts at both cuts. All 16 searches admitted
to the next stage came from the library in ten Round-3 reference reruns.
They ran in two groups of eight. We replaced weaker searches with copies or new library starts.

After one third of the budget, once a feasible design scored below zero, we restarted up to two
distinct lineages from their best points with fresh Adam moments. At three quarters of the budget
a copy of the leader continued alongside it, with its learning rate decreasing to 0.002.

\begin{figure}[t]
\centering
\includegraphics[width=\linewidth]{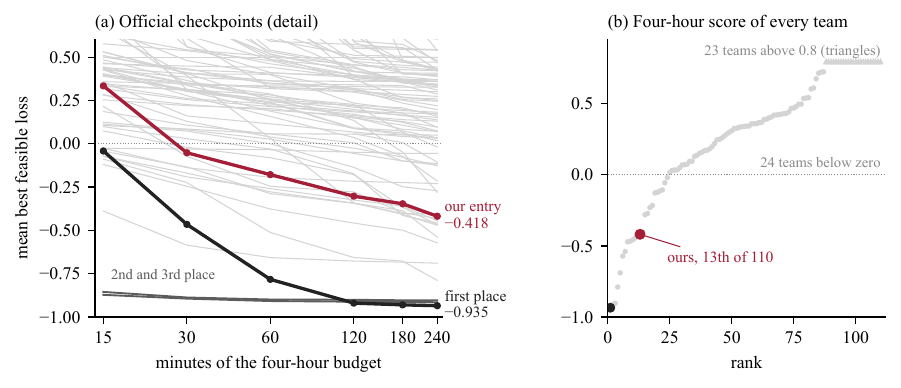}
\caption{\textbf{The official final round.} (a) Mean best feasible loss at checkpoints with all ten
runs recorded. The vertical range omits \TeamsAbove\ teams whose means stayed above 0.6.
Early checkpoints are upper bounds. (b) All 110 final scores by rank. Triangles mark values above 0.8.}
\label{fig:result}
\end{figure}

Our entry placed 13th of 110 with a mean feasible loss of $-0.418$ (standard error 0.055).
Only 24 teams averaged below zero. The top three scored $-0.935$, $-0.915$ and $-0.904$.
By the first checkpoint at 15 minutes, two teams had already improved on our four-hour mean
(Fig.~\ref{fig:result}). At four hours, even the worst individual result of the top three
was lower than our best \citep{learn2design2026challenge}.

\section{What limits detector sensitivity?}\label{sec:physics}
Several low-loss designs we examined during the challenge connected two or more 4\,km arms in series,
often through a directional beamsplitter. The arms stored megawatts of optical power.
Light mirrors elsewhere in the network could move appreciably under radiation pressure.
Making the mirrors rigid reduced the detected signal by three to five orders of magnitude in these tests.
We could not separate the contributions of ponderomotive squeezing and optical springs
\citep{kimble2001conversion,buonanno2002optical}.

We tested the ten endpoints from our first 192-start quasi-Newton library runs
(Fig.~\ref{fig:design}c). Making all mirrors below 1\,kg heavier increased loss by \HeavyLo\ to \HeavyHi.
Turning off every injected squeezer changed loss by less than \NoSqMax\ in absolute value.
High power and low mass need not coincide. On \ShowCase, the four light mirrors each carried
at most 0.69\,MW, well below the \ScanMw\,MW at the mirror we scanned.

Power limits alone cannot explain where our Adam searches stopped. Nine of ten selected Adam
endpoints reached the 3.5\,MW limit. After 100 more minutes with doubled limits,
the mean fell from $-0.686$ to $-0.809$. These designs violated the original limits. Later searches with a larger library and a
different optimiser reached lower loss under the original limits. Practical stability remains a
separate problem. A linearised model without feedback predicted unstable modes in all 133 designs
we checked, including designs from other sources.

\section{Search after the deadline}\label{sec:after}
\begin{figure}[t]
\centering
\includegraphics[width=\linewidth]{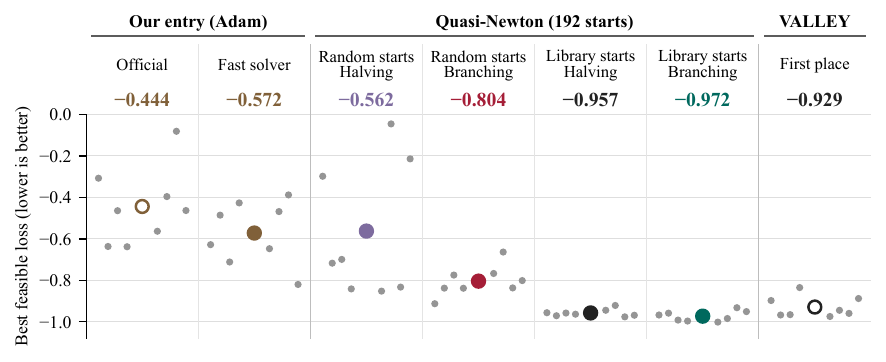}
\caption{\textbf{Four-hour results on the same eight topologies.} Within each column,
grey dots show c3--c10 from left to right. The number and large circle give the mean.
Open circles mark official results and filled circles mark runs with our solver on H100s.
Two endpoints from halving with random starts failed the reference power check (Table~\ref{tab:variants}).}
\label{fig:ladder}
\end{figure}

Figure~\ref{fig:ladder} compares four-hour runs on c3--c10. Our Adam entry averaged \LadSolver\
on the faster solver. With 192 library starts, quasi-Newton search averaged \LadLib\ with
successive halving and \LadLibBranch\ with branching. We compare these allocation rules below.

\subsection{A faster solver}\label{sec:solver}
We wrote a sparse solver for the same optical equations and released it as
\href{https://github.com/SebastianBoehler/difo}{\texttt{difo}} \citep{boehler2026difo}.
It evaluates each component only at its own matrix entries and reuses a fixed sparsity pattern
for each topology. The quasi-Newton experiments used the earlier \texttt{differometor\_fast} 0.1.0.

We checked that version and \texttt{difo} 0.2.0 against the reference
at ten previously optimised designs mapped into the same optimiser coordinates. Absolute loss
differences were below $2.2\times10^{-6}$ and relative gradient errors below $5.1\times10^{-5}$.
Feasibility agreed at each point and its 32 nearby perturbations. Other endpoints close to power
limits proved more sensitive (Sec.~\ref{sec:qn}).

We reran the submitted Adam method on the faster solver with all ten Round-4 topologies and
their official seeds. On one H100 per run it logged about 24 times as many evaluations and
improved the mean from $-0.418$ to $-0.549$. The paired gain was 0.131 (95\,\% CI 0.01 to 0.24),
with lower loss on eight of ten topologies. That closed about a quarter of the gap to first place.
The comparison includes changes in numerical behaviour and execution environment as well as speed.

\subsection{Screening designs at fewer frequencies}
We also followed library starts on a separate grid of ten frequencies over the same band, dropped
unpromising searches and evaluated survivors on the full 50-frequency grid. On A100s, this method
improved on an Adam control by 0.119 after 30 minutes on the ten Round-4 cases (95\,\% CI 0.081 to 0.157).
In separate four-hour runs the gain was 0.079 (CI $-0.020$ to 0.181). The method also used a larger
library, so the comparison cannot isolate the effect of frequency count.

\subsection{Vacuum noise in pruned designs}
Testing other frequency bands exposed an issue in Differometor 0.0.5. Pruning a design can leave
an open port on a directional beamsplitter. The simulator allowed light to leave that port without
adding the vacuum fluctuations entering it. Restoring this noise changed the loss of the former
best pruned broadband design in GraviTune \citep{klimesch2026gravitune} from $-1.135$ to $+0.61$,
in agreement with Finesse~3 \citep{finesse3,brown2020pykat}. The challenge template has no such
open ports, so this issue did not affect the official scores.

\subsection{Comparing starting points with a quasi-Newton search}\label{sec:qn}
We implemented the search step described in Section~3 of Ament's VALLEY paper \citep{ament2026valley}.
We did not have the winning code or its refined library. We therefore call this method VALLEY-inspired.
Each independent search, or \emph{lane}, estimates curvature from successive gradients.
It uses the absolute eigenvalues of that estimate to choose a descent direction and limits the
step using a trust radius adjusted after each trial. We use bounded coordinates, with
logarithmic scaling for lengths and masses. A query evaluates the loss and gradient of one lane.

Our expanded library contained \LibDesigns\ designs from 208 topologies, or 1,996 entries with rotations.
None came from Round 4 or our additional evaluation set. We added the last 95 designs
in 96 four-hour runs outside the per-target budget.

We used the lowest-loss design per topology, treating rotations and reflections as equivalent.
We rotated each design to match as many target cells as possible, copied settings between matching
components and used the source mean for each unmatched property. Random starts sampled each
setting uniformly within its bounds, leaving a 0.1\,\% margin at each end.

\emph{Successive halving} kept the better half by best feasible loss after 500, 1,000, 2,000 and
4,000 queries per lane, subject to a minimum of four survivors. This left 12 finalists from 192 starts
and four from 48. With the same set of 48 library starts on both solvers, the fast solver reached a mean loss
of $-0.887$ in 20 minutes. The reference solver reached $-0.883$ in four hours. At 120,000 queries
the means differed by only 0.004 (Appendix~\ref{sec:runs}).

\begin{table}[t]
\centering\small
\caption{\textbf{Search strategies on \CommonCases.} We report mean best feasible loss after four hours on one H100
per topology, as scored by the fast solver. Differences are paired against branching from 192 random starts
(mean $\pm$ standard error). A dagger marks a row with at least one failure of the reference power check.}
\label{tab:variants}
\begin{tabular}{lrlrr}
\toprule
Starts & Lanes & Allocation & Mean loss & vs. random branching, 192\\
\midrule
library$^\dagger$ & 48 & halving & $-$0.895 & $-$0.091 $\pm$ 0.021 \\
library & 192 & halving & $-$0.957 & $-$0.153 $\pm$ 0.022 \\
library (repeat)$^\dagger$ & 192 & halving & $-$0.952 & $-$0.148 $\pm$ 0.027 \\
library & 192 & branching & $-$0.972 & $-$0.169 $\pm$ 0.030 \\
\midrule
random & 96 & branching & $-$0.726 & $+$0.077 $\pm$ 0.096 \\
random$^\dagger$ & 192 & halving & $-$0.562 & $+$0.241 $\pm$ 0.109 \\
random & 192 & trimming & $-$0.701 & $+$0.103 $\pm$ 0.050 \\
random & 192 & branching & $-$0.804 & reference \\
random (repeat) & 192 & branching & $-$0.808 & $-$0.004 $\pm$ 0.034 \\
\midrule
random$^\dagger$ & 768 & trimming & $-$0.735 & $+$0.069 $\pm$ 0.025 \\
random & 768 & branching & $-$0.714 & $+$0.090 $\pm$ 0.038 \\
\bottomrule
\end{tabular}

\end{table}

With 192 starts, matched seeds and identical halving schedules, library starts gave a mean of
\DonUniA\ against \DonUniB\ for random starts (Table~\ref{tab:variants}). The difference was
\DonUniMean{} $\pm$ \DonUniSe, favouring the library on all \DonUniNWord\ topologies.
A repeat of the library runs changed the mean by \DonRepMean{} $\pm$ \DonRepSe.
Over all ten topologies, halving from 192 library starts averaged \QLib\ million queries,
about \QRatio\ times the \QFirst\ evaluations logged by first place.

Of \TabN\ endpoints in Table~\ref{tab:variants}, \TabFeas\ passed the 50-frequency reference power check,
including all branching endpoints. Noise losses agreed within \TabMaxDiff. The remaining penalties
were below $3\times10^{-10}$. We retain the in-run scores in the table. Library starts still beat
random starts under halving on all \DonUniRefNWord\ pairs that passed both checks
(\DonUniRefMean{} $\pm$ \DonUniRefSe).

On 52 additional generated topologies we compared 48 library starts with 192 random starts on A100s.
Four library runs failed. Of the \HSevenN\ complete pairs, \HSevenDeeper\ favoured the library
(mean difference \HSevenMean{} $\pm$ \HSevenSe). This comparison changes the number of starts as well
as their source.

\subsection{Branching near the best designs}\label{sec:branch}
\emph{Trimming} kept the best 24 lanes after 2,000 queries per lane and paused the rest in rank order.
When a finalist gained less than $3\times10^{-4}$ over 16,000 queries, went that long without a feasible
point or reached a step radius below $10^{-12}$ for 256 queries, the highest-ranked paused lane
resumed from its own state. With 192 random starts, trimming improved on halving by
\TrHalvAbs{} $\pm$ \TrHalvSe.

\begin{figure}[t]
\centering
\includegraphics[width=\linewidth]{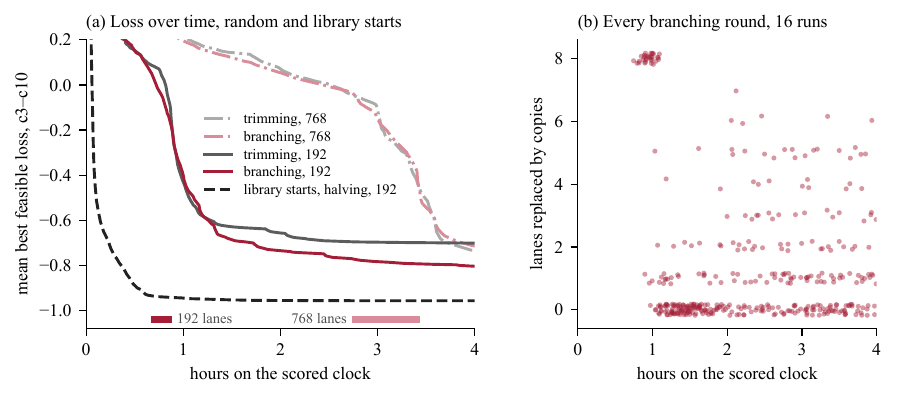}
\caption{\textbf{When the search reallocates its budget.}
(a) Mean best feasible loss on c3--c10.
Bars span the first cut times for branching from 192 and 768 random starts.
(b) Each dot is one round of branching from 192 random starts, including the repeat.
Vertical jitter separates overlapping counts.}
\label{fig:branch}
\end{figure}

\emph{Branching} adds periodic copying to trimming. After each finalist has made 2,000 more
queries, we replace up to eight of the worst with copies of the best. Copies start from their
parent's best feasible design with fresh curvature estimates and independent Gaussian offsets
(standard deviation $10^{-5}$ in optimiser coordinates). Each family can occupy at most three slots.
With 192 random starts, each of the first two rounds replaced eight lanes, yet \CopySmallZero\ of
\CopySmallRounds\ rounds made no copies (Fig.~\ref{fig:branch}b).

\begin{figure}[t]
\centering
\includegraphics[width=\linewidth]{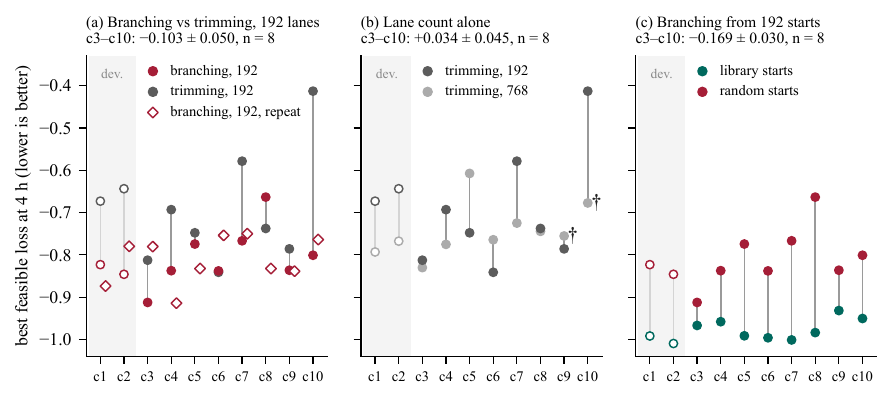}
\caption{\textbf{Paired four-hour results.} Lines connect the two methods on each topology.
Differences subtract the second method from the first and exclude the shaded development cases.
Diamonds show the branching repeat against the same control. Daggers mark endpoints that failed
the reference power check. Panel (c) holds the branching rule fixed and varies the source of the starts.}
\label{fig:paired}
\end{figure}

At one hour, branching and trimming from the same 192 random starts averaged \CkBrSOne\ and
\CkTrSOne. By four hours branching finished lower on \BrTrDeeper\ of \BrTrN\ topologies
(Fig.~\ref{fig:paired}a). The paired difference was \BrTrMean{} $\pm$ \BrTrSe\
(95\,\% paired $t$ interval \BrTrTLo\ to \BrTrTHi). Repeating branching against the same
trimming runs gave \BrTrRepMean{} $\pm$ \BrTrRepSe. Both comparisons depend on c10.
Without it the differences were \BrTrNoTenMean{} $\pm$ \BrTrNoTenSe\ and
\BrTrRepNoTenMean{} $\pm$ \BrTrRepNoTenSe.

With 768 random starts, only \RoundsBigLo--\RoundsBigHi\ branching rounds fit before the deadline,
against \RoundsSmallLo--\RoundsSmallHi\ at 192 (Fig.~\ref{fig:branch}a). At 768 starts, branching finished
\BrBigMean{} $\pm$ \BrBigSe\ above trimming. Trimming alone differed little between 192 and 768 starts
(Fig.~\ref{fig:paired}b). Starting with 96 random designs instead of 192 let branching begin earlier on every topology.
The smaller pool lowered loss on \BrSmallDeeper\ of \BrSmallN\ but raised the mean by \BrSmallAbs{} $\pm$ \BrSmallSe,
largely because of c3 and c6.

With branching fixed at 192 starts, library designs outperformed random starts on all eight topologies
(\LibRandomMean{} $\pm$ \LibRandomSe, Fig.~\ref{fig:paired}c). From the same library starts,
branching beat halving on \LibAllocDeeper\ of \LibAllocN\ topologies. The paired difference was \LibAllocMean{} $\pm$ \LibAllocSe\
(95\,\% paired $t$ interval \LibAllocTLo\ to \LibAllocTHi). All 20 endpoints in these two library batches passed the reference check.
Including the two development topologies, branching averaged \LibAllA\ against \LibAllB\ for halving and had lower loss on \LibAllDeeper\ of \LibAllN.

\section{Related and concurrent work}
Successive halving \citep{jamieson2016successive} and Hyperband \citep{li2018hyperband} allocate
more work to promising candidates. Population-based training \citep{jaderberg2017pbt} also copies
and perturbs successful candidates. Our branching rule copies the design and resets the optimiser.

VALLEY \citep{ament2026valley} won the challenge with 48 starts from an offline-refined library.
Ament reports that replacing those designs with quasi-random starts increased loss by 0.58.
Our comparison uses a different library, uniform random starts and a larger population.
Feyer reports a mean of $-1.162$ on Round 4 with Lux \citep{feyer2026lux}, which combines
library and random starts, perturbed restarts and its own simulator. The announcement gives
no Round-4 ablation that would attribute its result to any one of these choices.

\section{Limitations}
We ran each strategy once or twice per topology. Both comparisons of branching with trimming at
192 starts share the same trimming runs. For library starts, branching and halving used identical
initial coordinates but different versions of the search code. Branching also changed the first cut
and kept 24 finalists instead of 12. This comparison cannot isolate the effect of copying.
Our power checks address numerical feasibility in the benchmark. They do not address feedback
control or the optical losses of a physical instrument.

\section{Conclusion and outlook}
Branching from 192 library starts gave our lowest mean loss after four hours (\LibAllocA\ on eight
evaluation topologies, \LibAllA\ on all ten including the two development cases).
Library starts beat random starts on all eight under both rules. From identical library starts,
branching beat halving on just \LibAllocDeeper\ of \LibAllocN.

To isolate the effect of copying, we would fix the starts, first cut and finalist count.
We still need to test which settings transfer across optical design families or target sensitivities.

\section*{Code and data}
Our research repository \citep{boehler2026repo} includes the submitted package, search code and a
machine-readable \href{https://github.com/SebastianBoehler/Learn2Design-2026-research/tree/main/research_artifact/catalog}{experiment catalogue}.
Drawing on the Agent-Native Research Artifact approach of \citet{liu2026ara}, we document which
experiments motivated later trials, which served as controls and why we abandoned some branches.
The catalogue links to protocols and results where available. The analysis scripts in
Appendix~\ref{sec:runs} use per-run records of seeds, loss curves and final designs.
The solver is available separately \citep{boehler2026difo}.

\section*{Acknowledgements}
We thank Prof.\ Dr.\ Peter Gehler (T\"ubingen AI Center) for compute support and the organizers for the simulator,
benchmark and dataset. We used the T\"ubingen ML Cloud and thank the EuroHPC Joint Undertaking for access to Leonardo
at CINECA through the AI Factory Playground award \mbox{EHPC-AIF-2026PG01-1675}.

\clearpage
\begingroup
\raggedright\small
\setlength{\bibsep}{3pt}
\bibliographystyle{unsrtnat}
\bibliography{references}
\endgroup

\newcommand{\SolverRows}{%
Fast & $-$0.887 & $-$0.887 & $-$0.901 & 2,037,367 & 9,722 & 3,681 & 246 \\
Reference & $-$0.136 & $-$0.883 & $-$0.883 & 134,504 & 13,662 & 448 & 253 \\
}

\clearpage
\appendix
\section{Run records and solver comparison}\label{sec:runs}
\small
The search code is in
\texttt{lab/valley/}. The analysis directory is \texttt{docs/publications/preprint-202612/paper/}.
Its \texttt{numbers.json} maps each search variant and topology to a batch and run key.
Batch b163 supplies the designs in Figs.~\ref{fig:design} and~\ref{fig:transfer}.

\begin{table}[!ht]
\centering\small
\caption{\textbf{Quasi-Newton runs.} Each Round-4 row covers c1--c10.
For the main comparisons we use c3--c10 only. Paired batch identifiers denote complementary
sets of runs. The last two rows cover the same 52 additional topologies.}
\label{tab:runs}
\begin{tabular}{@{}llrllr@{}}
\toprule
Batch & Starts & Lanes & Allocation & Hardware and solver & Runs\\
\midrule
b158 & Library & 48 & Halving & H100, fast & 10\\
b159 & Library & 48 & Halving & H100, reference & 10\\
b163 & Library & 192 & Halving & H100, fast & 10\\
b169 & Library & 192 & Halving, repeat & H100, fast & 10\\
b218 & Library & 192 & Branching & H100, fast & 10\\
b217 & Random & 96 & Branching & H100, fast & 10\\
b173 & Random & 192 & Halving & H100, fast & 10\\
b213, b219 & Random & 192 & Trimming & H100, fast & 10\\
b212, b215 & Random & 192 & Branching & H100, fast & 10\\
b216 & Random & 192 & Branching, repeat & H100, fast & 10\\
b177 & Random & 768 & Trimming & H100, fast & 10\\
b211 & Random & 768 & Branching & H100, fast & 10\\
\midrule
b167 & Library & 48 & Halving & A100, fast & 48\\
b178 & Random & 192 & Halving & A100, fast & 52\\
\bottomrule
\end{tabular}
\end{table}

\subsection*{What the faster solver changed}
We paired b158 and b159 by topology, optimiser seed and starting coordinates.
Both used the same halving schedule and batches of up to 12 queries.
The table below gives means over all ten topologies. Loss is the best value judged feasible
during each run. The three timed operations exclude coordinate transformations and other overhead.

\begin{center}
\small
\begin{tabular}{@{}lrrrrrrr@{}}
\toprule
& \multicolumn{3}{c}{Mean loss at} & Queries & \multicolumn{3}{c}{Mean time in seconds}\\
\cmidrule(lr){2-4}\cmidrule(l){6-8}
Solver & 20 min & 120,000 queries & 4 h & in 4 h & Solver & Optimiser & Compile\\
\midrule
\SolverRows
\bottomrule
\end{tabular}
\end{center}

The four-hour difference (fast minus reference) was $-0.018\pm0.014$. On a separate CPU check
with the 50-frequency reference simulator, six fast and nine reference endpoints passed the power
limits. The five pairs that passed on both sides gave a rescored difference of $-0.003\pm0.025$.
We cannot establish a four-hour advantage from these pairs.

\subsection*{Development control}
On A100s we tested both solvers with quasi-Newton and plain Adam (b154, b160 and b156, b161, respectively).
Adam used a learning rate of 0.01 and gradient norm clipping at 1. We matched the 48 starts, coordinates and halving
schedule. Reference batches held four queries and fast batches held twelve. One of twelve reference
Adam runs failed to finish compilation. On the eleven complete cases the four-hour differences
(fast minus reference) were $-0.032\pm0.007$ for quasi-Newton and $-0.198\pm0.031$ for Adam,
using each solver's feasibility test. This Adam control lacked the restarts and schedule of our entry.

\subsection*{Recomputing the results}
The scripts \texttt{analysis.py} and \texttt{solver\_comparison.py} read the saved run records.
\texttt{rescore\_best.py} checks endpoints and \texttt{design\_data.py} computes the optical tests.
\texttt{figures\_story.py} draws Figures 1--4 and \texttt{figures.py} draws Figures 5--6.
Reanalysis requires the run records outside the source archive.

\end{document}